\documentclass[3p,times]{elsarticle}
\usepackage{graphicx}
\usepackage{amsmath}
\usepackage{color}
\usepackage{hyperref}
\usepackage[capitalise]{cleveref} 
\usepackage{subfigure}
\usepackage{bm}

\newcommand{\q}{{\bm q}}
\newcommand{\p}{{\bm p}}
\newcommand{\x}{{\bm x}}
\newcommand{\vv}{{\bm v}}
\newcommand{\G}{\Gamma}
\newcommand{\e}{\mathcal{E}_{\kappa}}
\DeclareMathOperator{\Tr}{Tr} 
\DeclareMathOperator{\tr}{tr} 
\DeclareMathOperator{\const}{const}
\def\eps{\varepsilon}

\begin{document}

\begin{frontmatter}

\title{Critical behaviour of branching and annihilating random walks under turbulent advection: a functional renormalization group study}

\author{Georgii Kalagov\corref{cor1}}
\ead{kalagov@theor.jinr.ru}

\author{Matej Kecer}%
\ead{kecer@theor.jinr.ru}

\address{Joint Institute for Nuclear Research, Joliot-Curie 6, 141980 Dubna, Russia}

\cortext[cor1]{Corresponding author}

\begin{abstract}
We study the effect of turbulent advection on the absorbing-state phase transition in branching and annihilating random walks with an odd number of offspring. The advecting velocity field is modelled by the incompressible, self-similar Kraichnan ensemble with roughness exponent $\xi$. Using the functional renormalization group, we identify three infrared scaling regimes in both $d=2$ and $d=3$, governed by the directed percolation, combined reaction–advection, and pure-advection fixed points. We determine their stability domains in the $(d, \xi)$ plane, calculate the corresponding  critical exponents, and obtain quantitative predictions for the phase boundaries in the space of microscopic reaction rates. At fixed branching rate, increasing the turbulent coupling shifts the phase boundary towards higher annihilation rates, thereby enlarging the active region of the phase diagram. This effect persists even when advection is irrelevant in the infrared and the transition remains in the directed percolation universality class.
\end{abstract}

\end{frontmatter}

\section{Introduction}
\label{sec:intro}

Non-equilibrium phenomena are ubiquitous in nature. Typical examples include hydrodynamic turbulence, diffusion-controlled chemical reactions~\cite{ovchinnikov1989kinetics}, roughening of growing interfaces~\cite{kardar1986,HALPINHEALY1995,Barabasi,LiviPoliti2025}, and collective motion in active matter~\cite{vicsek1995novel,toner1995long}. Two central questions in the statistical physics of these systems are how macroscopic behaviour emerges from microscopic dynamics and which features of those dynamics remain relevant at large spatial and temporal scales~\cite{Henkel2008,marro_dickman1999,krapivsky_book2010}. Many of these systems exhibit strong fluctuations and scale-invariant behaviour, allowing us to describe them in terms of universality classes~\cite{Odor2004} using field-theoretic and renormalization group (RG) methods~\cite{Vasilev2004, Zinn2002,Tauber2014}.

Of particular interest are continuous phase transitions between an active state and an absorbing one,  a configuration from which the system cannot escape. 
The paradigmatic universality class of such transitions is directed percolation (DP)~\cite{Sahini2003,Janssen2005,stauffer2018introduction}, whose field-theoretic description is closely related to Reggeon field theory in high-energy physics~\cite{Cardy80,Bartels2016}.  Percolation was originally introduced to describe transport through  random media~\cite{broadbent1957mathematical}; the DP universality class, however, extends well beyond this context encompassing models of epidemic spreading~\cite{Murray2002}, population dynamics~\cite{Tauber2012}, and forest fires~\cite{Albano1995}.

Branching and annihilating random walks (BARW)~\cite{cardy1996theory,cardy1998field} constitute a family of reaction-diffusion processes in which particles of a single species $A$ diffuse with diffusion coefficient $D$, branch according to $A\to(m+1)A$, and annihilate through $k A\to\emptyset$, with $m$ and $k$ denoting the numbers of offspring and reacting particles, respectively. The competition between branching and annihilation can give rise to a non-equilibrium absorbing state phase transitions. The critical behaviour of this transition depends in particular on $m$ and $k$. For pair annihilation ($k=2$), an even number of offspring ensures conservation of particle-number parity, allowing for critical behaviour distinct from that of DP~\cite{cardy1996theory,cardy1998field}.

We consider the case $m=1$ with pair annihilation, i.e. the reactions
\begin{equation}
    \label{eq:barw}
    A\to 2A, \quad 2A\to\emptyset,
\end{equation}
 with branching and annihilation rates $\sigma$ and $\lambda$, respectively. The active phase is characterised by a non-zero stationary particle density, whereas the empty configuration is an absorbing state because all reactions require at least one particle.
In mean-field theory, the system is active for any $\sigma>0$. The transition is therefore fluctuation-induced~\cite{cardy1998field}. Branching and annihilation together give rise to a self-destruction mechanism in which a particle can annihilate with its offspring before diffusion separates them. Since particle-number parity is not conserved, this mechanism generates an effective single-particle decay process $A\to\emptyset$ under coarse graining, even though this process is absent at the microscopic level.
For purely diffusive transport, the resulting transition belongs to the DP universality class~\cite{cardy1996theory,cardy1998field,jensen1993critical}.

Perturbative RG calculations have yielded the DP critical exponents to three-loop order in the $\eps$-expansion, with $\eps=4-d$~\cite{adzhemyan2023field}, and the critical equation of state and scaling functions have been derived to the same order~\cite{Mizisin3loop}. 
The location of the transition in the $(\lambda,\sigma)$ plane, by contrast, is non-universal. Cardy and T\"auber showed that in $d=2$ the critical branching rate vanishes exponentially as $\lambda\to0$~\cite{cardy1998field}.  Beyond perturbation theory, the functional renormalization group (FRG)~\cite{dupuis2021}  has been used both to estimate the critical exponents and to obtain quantitative phase diagrams in the $(\lambda,\sigma)$ plane for $d=1,2,3$~\cite{canet2004nonperturbative,Canet20041}. 
In particular, the FRG analysis revealed that in $d=3$ the critical value of $\lambda$ approaches a positive threshold as $\sigma\to0^+$.  
This threshold lies beyond the weak-annihilation regime accessible to perturbation theory. Lattice simulations in the same study confirmed its existence~\cite{Canet20041}. Subsequent studies investigated this threshold in the single-site approximation~\cite{Canet2006Singlesite} and obtained it exactly by expanding in $\sigma$ around  the pure-annihilation limit~\cite{Wschebor2013}. Cluster mean-field approximations have complemented these studies in $d=1$~\cite{Odor20041}.

The studies of BARW discussed above assume purely diffusive transport.
In many applications, however, the reacting particles are embedded in a medium whose dynamics cannot be neglected. Examples include chemical species and biological populations carried by turbulent flows~\cite{Tel2005,Perlekar2010}. Studies of related reaction-diffusion systems have shown that even thermal fluctuations of the surrounding medium can give rise to new infrared-stable regimes and modify the kinetics of the reacting species~\cite{HnaticHonkonen2000,hnativc2023two,Hnati2013}. The interplay between reaction kinetics and turbulent advection has been studied extensively in the context of DP. In the Kraichnan model~\cite{Falkovich2001}, the velocity field is Gaussian, incompressible, and delta-correlated in time, with self-similar spatial statistics characterised by the roughness exponent $\xi$. For this model,  the one-loop RG analysis of Ref.~\cite{AntonovKapustin} identified three non-trivial infrared scaling regimes in different regions of the $(d,\xi)$ plane. Advection is irrelevant in ordinary DP, whereas the reaction nonlinearity is irrelevant in the pure-advection regime. In the combined regime, both reactions and advection are relevant. The value $\xi=4/3$, associated with the Richardson-Obukhov law~\cite{Richardson2d,Richardson3d}, lies within the pure-advection regime in both $d=2$ and $d=3$. These investigations were subsequently extended to Kraichnan ensembles with a finite correlation time and compressibility~\cite{danvco2013critical,AntonovKapustin2016}  and to the stochastic Navier-Stokes ensemble~\cite{Honkonen2018}. In models of self-organised criticality and kinetic roughening, random velocity fields have also been found to modify the scaling behaviour and to give rise to analogous combined regimes~\cite{AntonovMDPI,AntonovLaRivista,ANTONOVnpb}. 

The perturbative RG studies cited above have addressed universal properties, including the fixed-point structure, stability domains, and critical exponents. They leave open whether and how incompressible Kraichnan advection shifts the critical line in the $(\lambda,\sigma)$ plane and how it modifies the endpoint of this line in the limit  $\sigma\to0^+$. Both are non-universal properties that cannot be inferred from the infrared fixed-point structure alone. In $d=3$, the endpoint lies at a finite annihilation rate, beyond the reach of weak-coupling expansions~\cite{Canet20041}. Since advection enhances particle transport, it is expected to compete with the self-destruction mechanism and thereby modify the phase boundary separating the active and absorbing states.

We investigate how turbulent advection affects both the universal critical behaviour of BARW at the absorbing-state transition and the location of the phase boundary. We address this question using the FRG, which is not restricted to small couplings near the Gaussian fixed point.  Previous FRG studies have yielded quantitative phase diagrams for BARW~\cite{canet2004nonperturbative,Canet20041} and have treated models of  turbulence~\cite{pagani2015functional,pagani2021spatio,Canet2016,Canet2022}. 
We consider the reactions given by \cref{eq:barw} in $d=2$ and $d=3$, with the particles advected by a velocity field drawn from the incompressible Kraichnan ensemble. 
We identify the infrared scaling regimes governed by the DP, combined reaction-advection, and pure-advection (Kraichnan) fixed points. We determine their stability domains in the $(d,\xi)$ parameter space and calculate the corresponding critical exponents.  Near $d=4$, our flow equations reproduce the one-loop fixed-point structure~\cite{AntonovKapustin}. We also determine the non-universal phase boundaries in the plane of microscopic reaction rates $(\lambda, \sigma)$. We find that increasing the turbulent coupling shifts the phase boundary towards higher annihilation rates and thereby enlarges the active region. This shift occurs in the combined regime and persists within the basin of attraction of the DP fixed point, where advection is irrelevant in the infrared and the transition remains in the DP universality class. 
An analytical treatment of the flow equations in the limit $\sigma\to0^+$ predicts that, for $\xi>0$, the critical line in $d=2$ ends at a finite annihilation threshold, whereas in the purely diffusive model the critical branching rate vanishes exponentially. In $d=3$, advection raises the threshold, which is already finite in the purely diffusive case.

The outline of this paper is as follows. In Sec.~\ref{sec:model}, we introduce the model, specify the statistics of the advecting velocity field, and formulate the FRG approach. In Sec.~\ref{sec:numeric}, we present numerical results for the universal and non-universal properties of BARW under turbulent advection, obtained by solving the FRG flow equations. In Sec.~\ref{sec:analyt}, we study the phase boundary analytically in the limit of a vanishing branching rate, $\sigma\to 0^+$. In Sec.~\ref{sec:conclusions}, we summarise our findings and outline directions for further research. Technical details of the derivations are deferred to the appendices.

\section{Field-theoretic description of BARW}
\label{sec:model}

\subsection{BARW under advection}

A field-theoretic description of a reaction-diffusion system can be
derived from its master equation using the Doi-Peliti
formalism~\cite{peliti1985,Tauber2014}. For the BARW model with particle diffusion
and advection by the velocity field $\vv$, the action is
\begin{align}
\label{eq:action}
    S[\Phi] =  \int_{X} \left[ \phi_2 \left(\partial_t + v_a \partial_a - D \nabla^2 \right)\phi_1   + \sigma \phi_1 \phi_2 + \sqrt{2 \lambda \sigma}\, \phi_1 \phi_2 ( \phi_1 - \phi_2 ) + \lambda (\phi_1 \phi_2)^2\right] + S_v[\vv], \quad \int_X \equiv \int \mathrm{d}^dx \int\limits_{-\infty}^{+\infty} \mathrm{d}t.
\end{align}
The fluctuating multicomponent field $\Phi = (\phi_1, \phi_2, \vv)$ depends on the space-time coordinate $X=(\x, t)$. Here, $\phi_1$ denotes the order-parameter field and $\phi_2$ the response field obtained by the Doi shift $\phi_2 \rightarrow 1+\phi_2$~\cite{cardy1996theory,cardy1998field}.  

We model the velocity field as a zero-mean Gaussian process that is delta-correlated in time. We assume that the field is incompressible, statistically homogeneous, isotropic, and stationary. Its statistical properties are encoded in the quadratic action
\begin{align}
\label{eq:action_velocity}
    S_v[\vv] =   \frac{1}{2} \int_{X_1, X_2}  v_a(X_1)\mathcal{D}^{-1}_{a b}(X_1,X_2)v_b(X_2), \quad  a,b=1,\dots,d,
\end{align}
where the covariance  $\mathcal{D}_{a b}(X_1, X_2) = \left< v_a(X_1) \, v_b(X_2)\right>$
has the Fourier representation (see~\ref{app:propagators}) 
\begin{align}
\label{eq:D}
 \mathcal{D}_{a b}(P_1, P_2) = f(\p_1) P_{ab}(\p_1) \delta(P_1+P_2).
\end{align}
For brevity, we set $P = (\omega,\p)$ and use $\delta(P_1+P_2)=(2\pi)^{d+1}\delta(\omega_1+\omega_2)\delta(\p_1+\p_2) $ to denote the associated $(d+1)$-dimensional delta function. Here, the transverse projector $P_{ab}(\p) = \delta_{ab}-{p_a p_b}/{p^2}$, with $p = |\p|$,  follows from the incompressibility of the flow, while the kernel $f(\p) =\gamma  p^{-d-\xi}$ specifies the scale-invariant spatial correlations of the velocity field. The exponent $\xi$ characterises the spatial roughness of
the velocity field in the Kraichnan ensemble. The corresponding
Hölder exponent is $\xi/2$. The limiting case $\xi = 2$ describes spatially smooth advection and corresponds to the Batchelor regime,
associated with scales below the viscous cutoff. For $\xi \in (0,2)$, the 
velocity field is spatially rough, providing a standard theoretical model of turbulent advection at high Reynolds numbers. In particular, the Richardson-Obukhov law  corresponds to $\xi=4/3$~\cite{Falkovich2001}. 

For the incompressible Kraichnan ensemble considered here,
the microscopic action in \cref{eq:action} is invariant under
a discrete transformation of the rapidity-reversal type, namely $ \phi_1(\x,t) \to  -\phi_2(\x,-t)$, $\phi_2(\x,t) \to  -\phi_1(\x,-t)$, and $\vv(\x,t) \to  -\vv(\x,-t)$. For homogeneous and stationary field configurations, this symmetry implies that the effective potential can be expressed
as a function of two independent invariants given by
\begin{align}
\label{eq:invar}
     \tau = \phi_1-\phi_2, \quad \rho = \phi_1 \phi_2.
\end{align}
We adopt this parametrisation in the FRG analysis below.

\subsection{Functional renormalization group treatment}

The central object of the FRG is the effective average action $\G_k[\Phi]$,  a scale-dependent functional that captures fluctuations with momenta larger than the running infrared scale $k$. This construction is realized by supplementing the microscopic action with a regulator term $R_k$ that suppresses low-momentum modes, thereby rendering the path integral infrared finite.   As $k$ varies, $\G_k[\Phi]$ interpolates continuously  between the microscopic description and the full effective action.  At the ultraviolet scale $k=\Lambda$, the regulator freezes all fluctuations, and  $\G_{\Lambda}[\Phi]$ coincides with the bare action. In the infrared limit, the regulator vanishes, and we recover the full effective action, $\G_{k\to 0}[\Phi]=\G[\Phi]$. The progressive inclusion of fluctuations as the scale decreases is governed by the exact Wetterich equation~\cite{berges2002,pawlowski2007, dupuis2021}
\begin{equation}
\label{eq:weq}
     \partial_s \G_k[\Phi]  = \frac{1}{2}  \hat{\partial}_s \Tr{ \ln(\G_k^{(2)}[\Phi]+R_k)}.
\end{equation}
Here, $s = \ln(k/\Lambda)$, and the derivative $\hat{\partial}_s$ acts exclusively on the regulator function $R_k$. The supertrace $\Tr$ extends over all  degrees of freedom. The operator $\G_k^{(2)}[\Phi]$  denotes the second functional derivative of the effective average action $\G_k[\Phi]$ with respect to the fields.

In the local potential approximation with running kinetic coefficients (LPA$^\prime$), we write the Galilean-invariant effective average action as
\begin{align}
\label{eq:gam_lpa}
   \G_k[\Phi] =  \int_{X} \left[ Z_k \phi_2 (\partial_t + v_a \partial_a)\phi_1 - D_k \phi_2 \nabla^2 \phi_1   +U_k(\phi_1, \phi_2)\right] + S_v[\vv].
\end{align}
The effective potential $U_k$ depends on the fields through the two invariants $\tau$ and $\rho$ defined in \cref{eq:invar}. The scale-dependent coefficients $Z_k$ and $D_k$ describe the renormalization of the temporal and spatial
derivative terms, respectively. In a more general derivative expansion, these coefficients may depend on both field invariants. Within the LPA$^\prime$ truncation, we neglect this dependence and retain only their
values at a chosen background field configuration.

The regulator matrix
$R_k$  in \cref{eq:weq} takes the form
\begin{align}
R_k = \begin{pmatrix}
0 & R^{\phi}_k & 0\\ 
 R^{\phi}_k & 0 &0 \\ 
0 & 0 & R^{v}_k
\end{pmatrix},
\end{align}
with optimised regulators of the Litim type~\cite{litim2000, litim2001}.
For the scalar sector, we choose   $R^{\phi}_k(\q) = D_k q^2 r_{\phi}(q^2/k^2)$ with the cutoff shape function
\begin{align}
\label{eq:cutoff}
   r_{\phi}(y) &= (y^{-1}-1)\Theta(1-y).
\end{align}
The velocity sector is regularised by $R^{v}_k(\q) = q^{d+\xi} r_v(q^2/k^2)/\gamma $ with
\begin{align}
\label{eq:cutoffv}
   r_{v}(y) &= (y^{-(d+\xi)/2}-1)\Theta(1-y).
\end{align}
Here, $\Theta$ denotes the Heaviside step function, understood
as the limit of a smooth regularisation with the convention
$\Theta(0)=1/2$. These regulators suppress low-momentum fluctuations with
$q < k$ while leaving modes with $q > k$ unaffected.
The chosen cutoff functions also simplify the momentum
dependence of the regularised propagators, allowing the
loop integrals in the RG flow equations to be evaluated
semi-analytically.

\subsection{Flow of the effective potential}

To obtain the flow equation for the effective potential $U_k$, we evaluate \cref{eq:weq} for constant background fields, $\phi_{1, 2} = \const$, and zero background velocity, $\vv = 0$. This gives
\begin{equation}
\label{eq:uflow}
     \partial_s U_k  = \frac{1}{2} \int_P \tr\left(G_k^{(2)} \partial_s R_k\right),  \quad  \int_{P} \equiv \int \frac{\mathrm{d}^dp}{(2\pi)^d} \int\limits_{-\infty}^{\infty} \frac{\mathrm{d} \omega}{2\pi}  \equiv  \int_{\p}   \int_{\omega},
\end{equation}
where the regularised propagator is defined by $ G_k^{(2)} = (\G_k^{(2)}[\Phi]+R_k)^{-1}$. To investigate critical behaviour, we seek scaling solutions of \cref{eq:uflow}. We therefore define the renormalized fields (denoted by an overbar), the effective potential, and the turbulent coupling in dimensionless form by
\begin{align}
\label{eq:renorm_variable}
\bar{\phi}_{1,2} = Z_k^{1/2} k^{-d/2}  {\phi}_{1,2}, \quad u_k(\bar{\phi}_1,\bar{\phi}_2)= Z_k D_k^{-1} k^{-d-2} U_k(\phi_1,\phi_2), \quad  g_k =  Z_k  D_k^{-1}  k^{-\xi}\gamma.  
\end{align}
The flow in these variables is autonomous and has no explicit dependence on the RG scale. 
A fixed point of the RG flow is characterised by a stationary dimensionless potential $u^*(\bar{\phi}_1,\bar{\phi}_2)$ satisfying $\partial_s u^*(\bar{\phi}_1,\bar{\phi}_2) = 0$, together with stationary values of the remaining dimensionless couplings. The scale dependence of $Z_k$ and $D_k$ enters the RG flow through the anomalous dimensions
\begin{align}
\label{eq:etas}
  \eta^{(Z)}_k = -\partial_s \ln Z_k, \quad   \eta^{(D)}_k = -\partial_s \ln D_k.
\end{align}
These quantities enter both the fixed-point equation and the stability analysis of perturbations around the fixed point. The full scaling dimension of the fields is  $\Delta_{\phi_{1,2}} = (d+\eta^{(Z)})/2$.  The dynamic critical exponent associated with the dispersion relation $\omega \sim k^z$ is  given by $z = 2-\eta^{(D)} + \eta^{(Z)}$, where  $\eta^{(D,Z)} = \lim\limits_{k\to 0}  \eta^{(D, Z)}_k$. The expression for the dynamic exponent follows from the relative scaling of the frequency and diffusive terms in the inverse propagator. 
 
Evaluating \cref{eq:uflow} as described in~\ref{app:appflow} gives the flow equation for the dimensionless effective potential
\begin{align}
\label{eq:uflow_res}
\partial_s u_k &= -(d+2+\eta^{(Z)}_k-\eta^{(D)}_k)\, u_k + \frac{1}{2}(d+\eta^{(Z)}_k)\,(\bar{\phi}_1 u_k^{(1,0)} + \bar{\phi}_2 u_k^{(0,1)}) +\left(1 - \frac{\eta^{(D)}_k}{d+2}\right)   \frac{1 +u_k^{(1,1)}}{\sqrt{\left(1+ u_k^{(1,1)}\right)^2 - u_k^{(2,0)} u_k^{(0,2)}}},
\end{align}
where the derivative is taken at fixed dimensionless fields.  We write $u_k^{(n,m)} = \partial^{(n+m)}u_k(\bar{\phi}_1,\bar{\phi}_2)/\partial \bar{\phi}_1^n \partial \bar{\phi}_2^m$ for $n,m \geq 0$.   In practice, several strategies can be employed to determine fixed-point solutions, including shooting methods~\cite{Morris1994,Codello2012}; global numerical integration~\cite{Borchardt2015,Murgana2023}; local series expansions around a given point~\cite{Aoki1998}; and recently developed techniques based on physics-informed neural networks~\cite{pinn1,pinn2}.
We expand the potential in a Taylor series around its running minimum to improve convergence and numerical stability~\cite{Aoki1998,Bartels2016}. The expansion coefficients parametrize the local couplings retained in the approximation.  We obtain the flow of these couplings by matching coefficients in the flow equation for the potential. To obtain a finite set of coupled flow equations, we expand the potential around the background defined by $\bar{\phi}_1=\bar{\phi}_1(k)$ and $\bar{\phi}_2=0$. The dimensionful stationary density in the infrared, $\lim\limits_{k\to0}\phi_1(k) \neq 0$,  determines the order parameter of the absorbing-state transition. Probability conservation and causality imply $u_k(\bar{\phi}_1,0)=0$~\cite{cardy1998field}. Thus, stationarity requires $u^{(0,1)}_k(\bar{\phi}_{1},0)=0$.  We approximate the potential by a polynomial of total degree at most
$N$ in the fields $\bar{\phi}_1$ and $\bar{\phi}_2$. Using the
invariants defined in \cref{eq:invar}, we expand the potential around the running background as
\begin{align}
\label{eq:dim_taylor}
   u_k(\bar{\tau}, \bar{\rho}) =  \sum_{L=1}^{N-2} \sum_{\ell=0}^{[L/2]}  u_{L-2 \ell,\ell+1} \frac{(\bar{\tau}- \bar{\tau}_0)^{L-2 \ell}}{(L-2\ell)!}  \frac{\bar{\rho}^{\ell+1}}{(\ell+1)!},  \quad \bar{\tau}_0 = \bar{\phi}_1(k),
\end{align}
where $u_{m,n}$ are scale-dependent couplings.
The upper limit $N-2$ accounts for the common factor $\bar{\rho}$, which is quadratic in the fields.
Linearising the flow of the  local couplings $u_{n,m}$ around the fixed point yields the stability matrix used to determine the critical exponents (see~\ref{sec:exponents}).

The coefficient of the non-local velocity term, $\gamma$, is not renormalized. The turbulent coupling therefore depends on the RG scale only through its explicit scale factor, the field renormalization factor, and the diffusivity. Differentiating the definition of the turbulent coupling in \cref{eq:renorm_variable} gives $\partial_s g_k = \beta_g$, where the corresponding $\beta$-function is 
\begin{align}
\label{eq:g_flow}
    \beta_g = (\eta^{(D)}_k-\eta^{(Z)}_k-\xi) g_k.
\end{align}
To calculate the anomalous dimensions $\eta^{(Z)}_k$ and $\eta^{(D)}_k$, we derive the flow equations for $Z_k$ and $D_k$. This closes the system of equations given in \cref{eq:uflow_res,eq:g_flow}.

 \subsection{Anomalous dimensions}

We determine the field renormalization factor $Z_k$ and the running diffusivity $D_k$ by projecting the two-point vertex function onto its frequency- and momentum-dependent components at the background fields $\bar{\phi}_1=\bar{\phi}_1(k)$ and $\bar{\phi}_2=0$. Within the present truncation, the non-trivial off-diagonal part of the two-point vertex function takes the form $ \G^{(2)}_{21}(P,Q) =\bar{\G}^{(2)}_{21}(P)\delta(P+Q)$ (see~\ref{app:propagators}), where
\begin{align}
    \bar{\G}^{(2)}_{21}(P) = -i Z_k \omega+D_k p^2+U_k^{(1,1)}.
\end{align}
Differentiating with respect to the external frequency and momentum then gives
\begin{align}
\label{eq:ZD}
    Z_k = i\lim_{P\to0}\frac{\partial}{\partial \omega}\bar{\G}^{(2)}_{21}(P), \quad  D_k = \lim_{P\to0}\frac{\partial}{\partial p^2}\bar{\G}^{(2)}_{21}(P).
\end{align}
Applying these projections to the flow of the two-point vertex function yields the scale derivatives of the kinetic coefficients (see~\ref{app:gamma2_flow}).  We thus obtain the anomalous dimension of the field renormalization factor
\begin{align}
\label{eq:etaz}
    \eta^{(Z)}_k = \frac{1}{4} \left(1 - \frac{\eta^{(D)}_k}{d+2}\right)  \left[2\frac{u_k^{(1,2)} u_k^{(2,1)}}{(1+u_k^{(1,1)})^3}-3\frac{ u_k^{(0,2)}\left[u_k^{(2,1)}\right]^2 }{(1+u_k^{(1,1)})^4}\right],
\end{align}
and the anomalous dimension of the diffusivity
\begin{align}
\label{eq:etad}
    \eta^{(D)}_k &= \frac{1}{4} \left[ \frac{ u_k^{(1,2)} u_k^{(2,1)}}{(1+u_k^{(1,1)})^3}- 2\frac{u_k^{(0,2)}\left[u_k^{(2,1)}\right]^2 }{(1+u_k^{(1,1)})^4}\right]+\frac{d-1}{2d} (d+\xi)  g_k. 
\end{align}
The first contribution to $\eta^{(D)}_k$ originates from fluctuations of the 
reacting particles' density fields, whereas the term proportional to the coupling $g_k$ is generated by turbulent advection. Finally, we insert the anomalous dimensions from \cref{eq:etaz,eq:etad} into the flow equations in \cref{eq:uflow_res,eq:g_flow} to close the LPA$^\prime$ system. The fixed-point equation is then solved using the Taylor expansion method  described in~\ref{sec:exponents}. The next section presents our numerical estimates of the critical exponents and the phase diagram. Near $d=4$, the FRG results reproduce the one-loop RG functions of Ref.~\cite{AntonovKapustin} (see~\ref{sec:AK_compare}).

\section{Numerical results}
\label{sec:numeric}

We first examine how the critical
behaviour depends on the roughness exponent $\xi$ and then
investigate how the strength of advection affects the phase
boundary at fixed $\xi$.

\subsection{Critical regimes and scaling exponents}

We solve \cref{eq:uflow_res,eq:g_flow} together with
\cref{eq:etaz,eq:etad} within the LPA$^\prime$ truncation. In both $d=2$ and $d=3$, increasing $\xi$ at non-zero turbulent coupling
leads to two successive changes in the critical behaviour. At small
$\xi$, advection is irrelevant in the infrared, and the transition belongs
to the DP universality class. At intermediate $\xi$, both reactions and
advection contribute to the critical scaling. At still larger $\xi$, the
reaction nonlinearity becomes irrelevant, and the pure-advection
(Kraichnan) fixed point governs the transition. In $d=1$, the advective
contribution to \cref{eq:etad} vanishes owing to the factor $d-1$, and
the model reduces to ordinary DP.

\begin{table}[htbp]
     \begin{tabular}{@{}lcc@{}}
        \hline
        Fixed point
            & $d=2$ ($\xi_c \simeq 0.1184$)
            & $d=3$ ($\xi_c \simeq 0.0930$) \\
        \hline
        Directed percolation (DP)
            & $0 \leq \xi \leq \xi_c$ & $0 \leq \xi \leq \xi_c$ \\
        Combined reaction--advection
            & $\xi_c < \xi \leq 1$    & $\xi_c < \xi \leq 1/2$    \\
        Pure advection (Kraichnan)
            & $\xi > 1$               & $\xi > 1/2$                 \\
        \hline
    \end{tabular}
    \centering
    \caption{Ranges of the velocity roughness exponent  $\xi$ for which each fixed point is stable in the infrared. The dimension-dependent threshold $\xi_c$ marks the crossover
    from DP to the combined reaction-advection regime.}
    \label{tab:stability_regions}
\end{table}

The dynamic exponent $z$ of ordinary DP determines when advection becomes
relevant. Linearising \cref{eq:g_flow} at the DP fixed point, where
$g_*=0$, gives $2-z-\xi$ as the eigenvalue associated
with the turbulent coupling. Since $s=\ln(k/\Lambda)$ decreases towards
the infrared, a weak advective perturbation decays for
$\xi<2-z$ and grows for $\xi>2-z$.
We obtain $z=1.9069$ in $d=3$ and $z=1.8816$ in $d=2$
(cf.~Ref.~\cite{canet2004nonperturbative}). The corresponding crossover occurs at $\xi=\xi_c$  (see \cref{tab:stability_regions}). The lower
boundary $\xi_c$ of the combined regime shifts only slightly between the two
dimensions, whereas its upper boundary moves from $\xi=1/2$ in $d=3$
to $\xi=1$ in $d=2$. Reactions and advection thus jointly determine the
scaling over a considerably wider interval of $\xi$ in two dimensions than in three.  The value $\xi=4/3$ lies in the pure-advection regime in both dimensions.

\begin{figure}[htbp]
    \centering
    \includegraphics[width=0.8\textwidth]{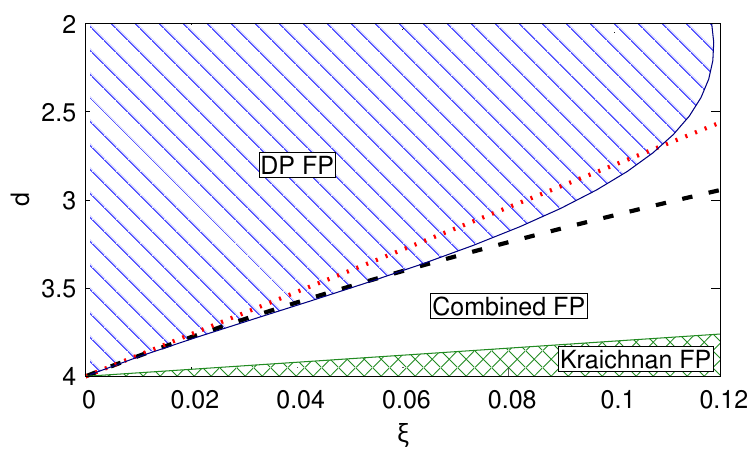}
    \caption{Infrared stability domains in the small-$\xi$ region of
    the $(d,\xi)$ plane. The regions with blue hatching, no shading, and green
    cross-hatching correspond to the DP, combined, and Kraichnan
    fixed points, respectively. The solid blue curve separates the DP
    and combined regimes in the present FRG truncation. The red dotted
    and black dashed curves show the one-loop~\cite{AntonovKapustin}
    and two-loop~\cite{birnvsteinova2019passive} estimates of this
    boundary. The three approaches give the same boundary between the
    combined and pure-advection regimes (solid green line).}
    \label{fig:FP_stab_reg}
\end{figure}

Figure~\ref{fig:FP_stab_reg} compares the FRG stability domains with
those obtained in the double expansion in $\eps=4-d$ and $\xi$.
Near $d=4$, all three estimates of the boundary between the DP and
combined regimes are close. In $d=3$, the FRG estimate lies between
the one- and two-loop results. At the combined fixed point, the turbulent coupling satisfies $g_*\neq 0$.  It then follows from \cref{eq:g_flow} that $\eta^{(D)}-\eta^{(Z)}=\xi$.  The spatial statistics of the velocity field therefore fix the dynamic exponent $z = 2-\xi$. As $\xi$ increases, the critical relaxation time grows less steeply with the spatial correlation length. The same relation for the  dynamic exponent holds at the Kraichnan fixed point. The dynamic exponent $z$ alone therefore cannot distinguish the two regimes.

\begin{figure}[htbp]
    \centering
    \begin{tabular}{@{}c@{\hspace{0.04\linewidth}}c@{}}
          $d=2$ & $d=3$ \\[2pt]
        \includegraphics[width=0.48\linewidth]{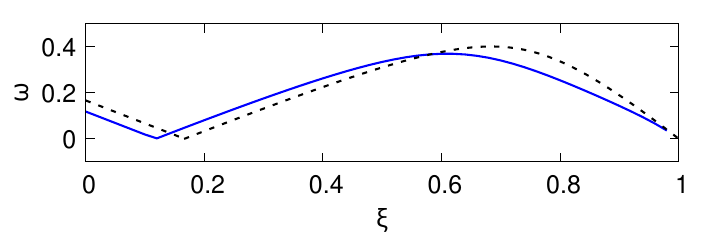} &
        \includegraphics[width=0.48\linewidth]{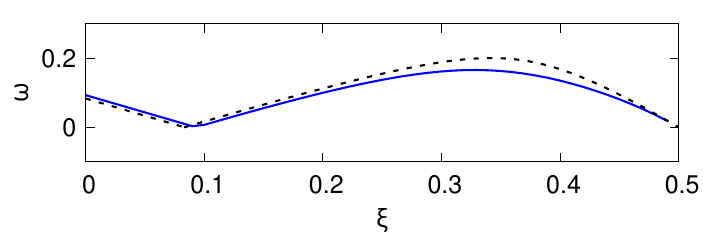} \\[4pt]
        \includegraphics[width=0.48\linewidth]{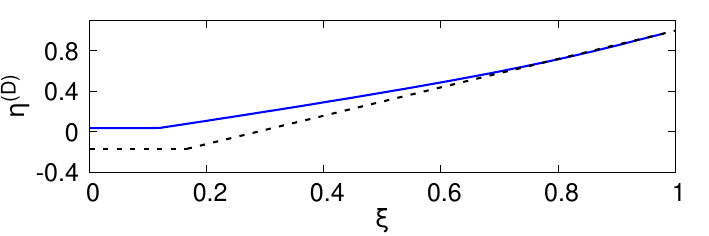} &
        \includegraphics[width=0.48\linewidth]{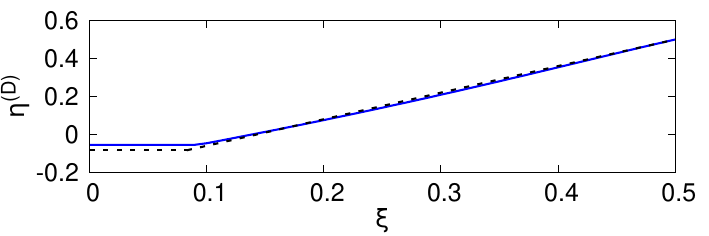} \\[4pt]
        \includegraphics[width=0.48\linewidth]{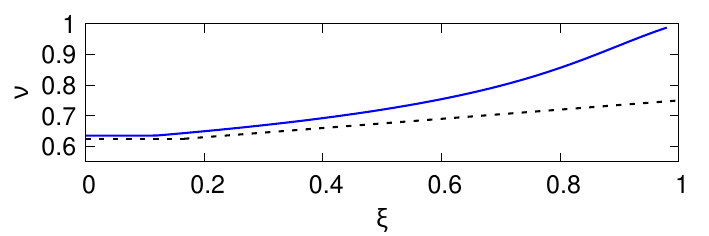} &
        \includegraphics[width=0.48\linewidth]{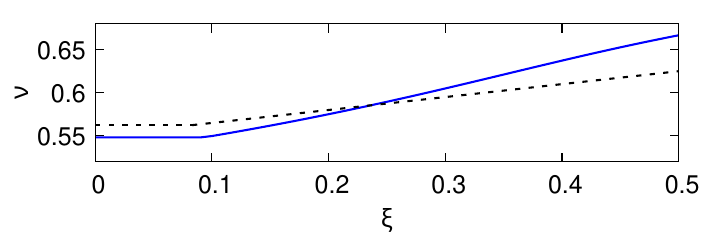}
        \end{tabular}
    \caption{Critical exponents as functions of the velocity roughness
    exponent $\xi$ in $d=2$ (left column) and $d=3$ (right column).
    From top to bottom, the rows show the correction-to-scaling exponent
    $\omega$, the anomalous dimension $\eta^{(D)}$ of the diffusivity,
    and the spatial correlation-length exponent $\nu$. Solid blue curves
    show the FRG results, and dashed black curves the one-loop
    predictions of Ref.~\cite{AntonovKapustin}. The cusp in each $\omega(\xi)$ curve marks the crossover  from DP to the combined reaction-advection regime as $\xi$ increases.}
    \label{fig:exponents}
\end{figure}

Figure~\ref{fig:exponents} shows how
the crossover affects the spatial correlation-length exponent $\nu$
and the anomalous dimension $\eta^{(D)}$. Both are independent of
$\xi$ in the DP regime and increase continuously with $\xi$ in the
combined regime. A larger value of $\nu$ means that the spatial correlation length
diverges more rapidly as the transition is approached.
This effect is particularly pronounced in $d=2$, where the FRG
estimate of $\nu$ approaches unity near the upper end of the combined
regime. The one-loop estimate increases much more slowly.

In the DP regime in $d=2$, the FRG estimate of $\eta^{(D)}$ is
slightly positive, whereas the one-loop estimate is negative.
In $d=3$, the two curves lie close together. Both start at a negative
DP value and cross zero within the combined regime. According to
\cref{eq:etas}, this change of sign marks the point at which the running diffusivity $D_k$ begins to increase towards the infrared. The correction-to-scaling exponent $\omega$ varies with $\xi$ even
within the DP regime. As $\xi$ approaches $2-z$ from
below, the decay of the turbulent coupling slows down, and $\omega$
tends to zero. Within the combined regime, $\omega$ rises to
a broad maximum and falls towards zero again at the boundary with
the pure-advection regime. In both dimensions, the approach to
asymptotic scaling is therefore particularly slow near the two
boundaries of the combined regime. This behaviour guided our choice of the roughness exponent $\xi$  for the numerical determination of the phase diagrams in the combined
regime (see~\cref{fig:phase_d2_b,fig:phase_d3_b}).  For computational convenience, we chose $\xi=0.5$ in $d=2$ and
$\xi=0.3$ in $d=3$. In each dimension, the chosen value lies near
the maximum of $\omega(\xi)$. Corrections to scaling therefore decay relatively rapidly, and the critical RG trajectories converge more quickly
to the combined fixed point.

\subsection{Effects of advection on the phase diagram}

To construct the phase diagram, we integrate the FRG flow equations
from the ultraviolet scale $k=\Lambda$ towards the infrared. We fix
one of the two microscopic reaction rates and fine-tune the other
so that the position $\bar{\phi}_1(k)$ of the minimum of the
dimensionless potential $u_k$ approaches
its fixed-point value as $k\to0$. The pairs of initial reaction
rates obtained in this way trace out the critical line separating
the active and absorbing phases. We parametrise the phase diagram
in terms of the dimensionless microscopic branching and annihilation
rates $\tilde{\sigma}=\sigma/(D\Lambda^2)$ and
$\tilde{\lambda}=\lambda\Lambda^{d-2}/D$, respectively.
The roughness exponent $\xi$ and the microscopic turbulent coupling
$g\equiv g_{k=\Lambda}=\gamma/(D\Lambda^\xi)$ are held fixed
along each critical line.

\begin{figure}[htbp]
    \centering
    \setlength{\subfigcapskip}{3pt}
    \begin{tabular}{@{}c@{\hspace{0.04\linewidth}}c@{}}
        $d=2$ & $d=3$ \\[2pt]
        \subfigure[$\xi=0$]{
            \includegraphics[width=0.48\linewidth]{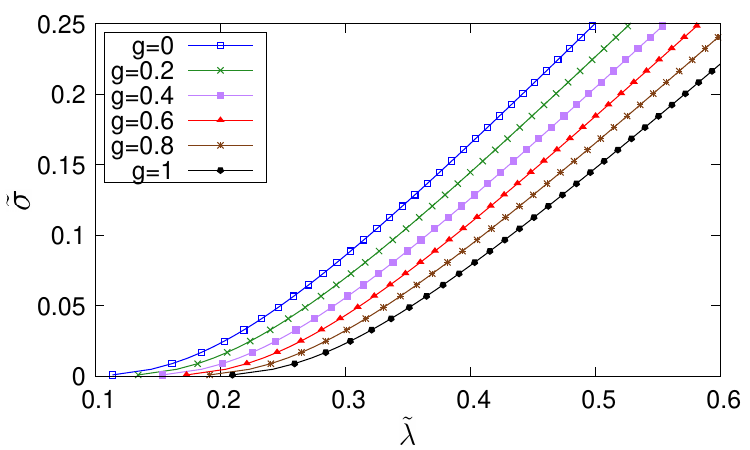}
            \label{fig:phase_d2_a}} &
        \subfigure[$\xi=0$]{
            \includegraphics[width=0.48\linewidth]{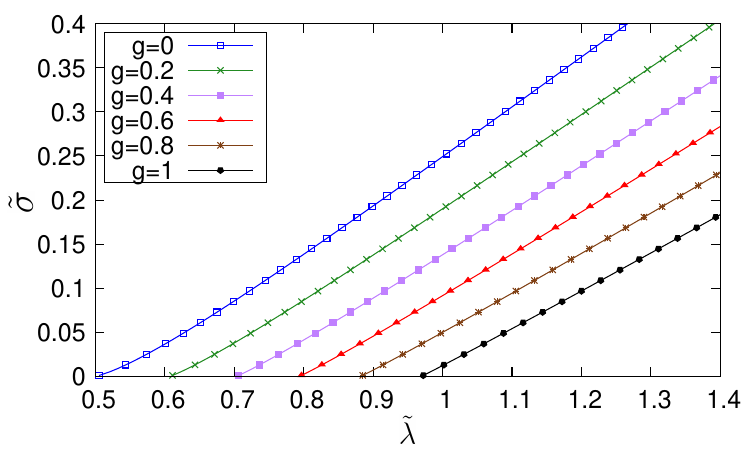}
            \label{fig:phase_d3_a}} \\[4pt]
        \subfigure[$\xi=0.5$]{
            \includegraphics[width=0.48\linewidth]{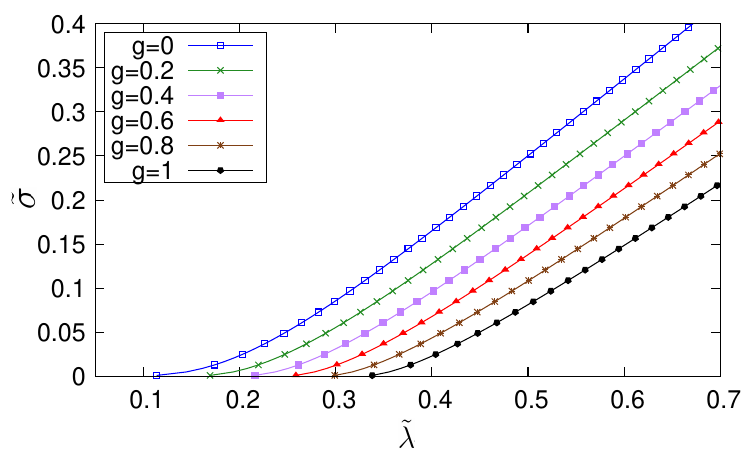}
            \label{fig:phase_d2_b}} &
        \subfigure[$\xi=0.3$]{
            \includegraphics[width=0.48\linewidth]{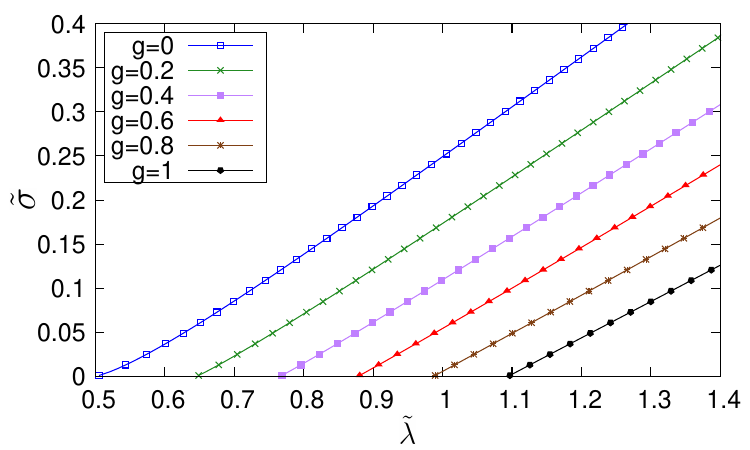}
            \label{fig:phase_d3_b}}
    \end{tabular}
    \caption{Phase boundaries in the
    $(\tilde{\lambda},\tilde{\sigma})$ plane for $d=2$
    (left column) and $d=3$ (right column). For $g>0$, the transition
    is governed by the DP fixed point in the top row and by the
    combined reaction-advection fixed point in the bottom row.
    The active phase lies above each curve and the absorbing phase
    below it.}
    \label{fig:phase}
\end{figure}

Figure~\ref{fig:phase} presents the resulting phase diagrams for
two representative values of $\xi$ in each spatial dimension.
For each pair $(\xi,g)$, the active phase lies above the critical
line in the $(\tilde{\lambda},\tilde{\sigma})$ plane and the
absorbing phase below it. The curve at $g=0$ corresponds to
purely diffusive BARW and is therefore independent of $\xi$.
For $\xi=0$, the transition belongs to the DP universality class
for all values of $g$ considered. For $\xi=0.5$ in $d=2$ and
$\xi=0.3$ in $d=3$, the combined reaction-advection fixed point
governs the transition for any non-zero turbulent coupling.

In the absence of advection, a higher annihilation rate is required
to reach the absorbing phase in $d=3$ than in $d=2$ at a given
branching rate. In both dimensions, increasing $g$ systematically
shifts the critical line towards higher annihilation rates.
Equivalently, at fixed $\tilde{\lambda}$, a lower branching rate
suffices to sustain activity. Turbulent advection thus enlarges
the active region of the phase diagram in both the DP and the
combined reaction-advection regimes. The direction of this shift is consistent with the suppression
of the self-destruction mechanism discussed in Sec.~\ref{sec:intro}.
When a particle annihilates with its offspring shortly after
branching, the net effect of the two successive reactions is the
loss of one particle.  By increasing the relative dispersion of the
two particles, advection can reduce the probability that they
annihilate and thereby suppress this effective decay process.

The persistence of the shift at $\xi=0$ illustrates the distinction
between universal critical behaviour and the non-universal location
of the phase boundary. Although the turbulent coupling $g_k$ vanishes
in the infrared along the critical trajectory, it contributes to
the flow of the diffusivity $D_k$ at finite scales through
\cref{eq:etad}. Consequently, the microscopic reaction rates for
which the RG flow approaches the DP fixed point depend on the
initial strength of advection. Varying $g$ at fixed reaction rates
can therefore drive the system across the phase boundary while
the transition remains in the DP universality class.

\begin{figure}[htbp]
    \centering
    \setlength{\subfigcapskip}{3pt}
    \begin{tabular}{@{}c@{\hspace{0.04\linewidth}}c@{}}
        $d=2$ & $d=3$ \\[3pt]
        \subfigure[$\xi=0$]{
            \includegraphics[width=0.48\linewidth]{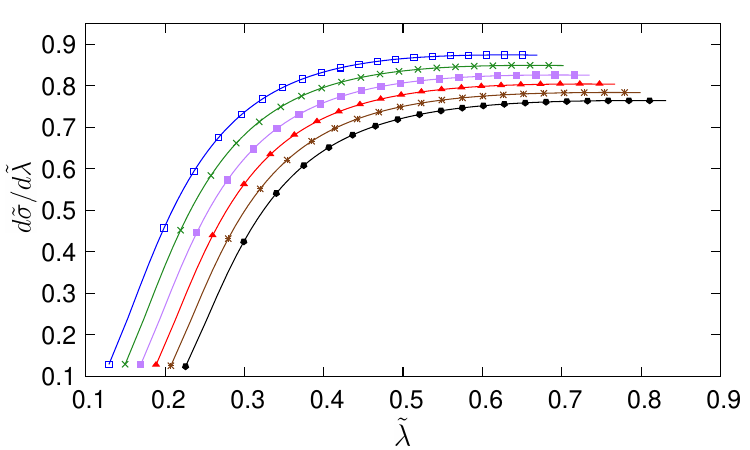}
            \label{fig:slopes_d2_a}} &
        \subfigure[$\xi=0$]{
            \includegraphics[width=0.48\linewidth]{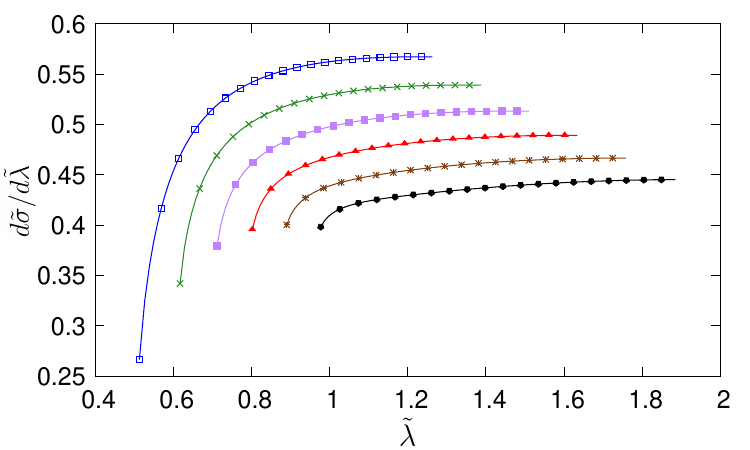}
            \label{fig:slopes_d3_a}} \\[4pt]
        \subfigure[$\xi=0.5$]{
            \includegraphics[width=0.48\linewidth]{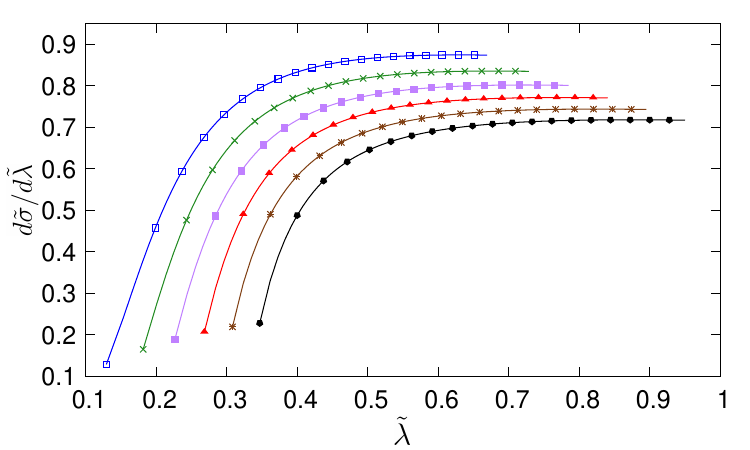}
            \label{fig:slopes_d2_b}} &
        \subfigure[$\xi=0.3$]{
            \includegraphics[width=0.48\linewidth]{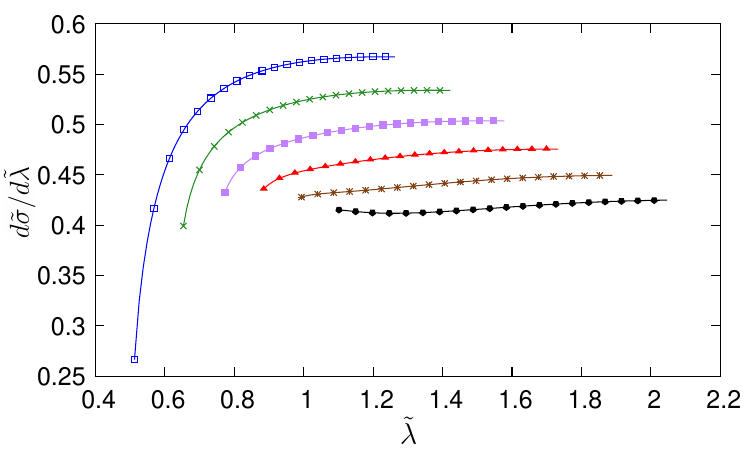}
            \label{fig:slopes_d3_b}}
    \end{tabular}
    \caption{Slope $\mathrm{d}\tilde{\sigma}/\mathrm{d}\tilde{\lambda}$
    of the critical line as a function of $\tilde{\lambda}$ for $d=2$
    (left column) and $d=3$ (right column). Panels (a)--(d) correspond
    to those in \cref{fig:phase} and use the same colours
    and symbols for each value of the turbulent coupling $g$.}
    \label{fig:slopes}
\end{figure}

To quantify how the displacement of the phase boundary depends
on the annihilation rate, we examine the slope of the critical line,
$\mathrm{d}\tilde{\sigma}/\mathrm{d}\tilde{\lambda}$, shown in
\cref{fig:slopes}. In both dimensions, the slope decreases
systematically with increasing $g$ at fixed $\xi$ and
$\tilde{\lambda}$. With stronger advection, a smaller increase in the
branching rate is therefore needed to offset a given increase in the
annihilation rate and keep the system at criticality.  The effect of advection on the curvature of the critical line
depends on the spatial dimension. In $d=2$, the slope rises
steeply with $\tilde{\lambda}$ at weak branching and gradually
levels off at larger annihilation rates for all values of $g$
considered (see~\cref{fig:slopes_d2_a,fig:slopes_d2_b}). In $d=3$, this variation becomes
progressively weaker as $g$ increases. In particular,
for $\xi=0.3$ and $g=1$, the critical line is nearly linear
over the entire range of annihilation rates explored (see~\cref{fig:slopes_d3_b}). This behaviour emerges
in a regime of strong advection and large annihilation rates. The non-perturbative FRG allows us to determine the location and shape of the phase boundary without a weak-coupling expansion in either microscopic parameter.

The behaviour of the critical line at small but finite branching
rates raises the question of how advection affects its endpoint
in the limit $\sigma\to0^+$. In $d=2$, the critical branching
rate of purely diffusive BARW vanishes exponentially as
$\tilde{\lambda}\to0$ (see~\cref{eq:cardy}). At finite numerical
resolution, such a critical line may appear to terminate at a
positive annihilation rate. In $d=3$, a finite annihilation
threshold exists even in the absence of
advection~\cite{Canet20041}. In Sec.~\ref{sec:analyt}, we therefore use
an analytical approach to determine whether advection
generates a finite annihilation threshold in $d=2$ and how
it affects the threshold already present
in $d=3$.

\section{Analytical results in the limit of weak branching}
\label{sec:analyt}

To complement the numerical results of the preceding section,
we examine the phase boundary analytically in the limit
$\sigma\to0^+$. Our main objective is to determine how turbulent
advection affects the existence and location of the annihilation
threshold in two and three dimensions. In the absence of advection, our approximation recovers the exponential dependence of the
critical branching rate on the annihilation rate in $d=2$. Cardy and T\"auber~\cite{cardy1998field} obtained this result
by resumming perturbative bubble diagrams.

We approximate the dimensionful effective
potential by
\begin{align}
     U_k &= U_{1,k} \,  \rho (\tau-U_{0,k}) + \frac{U_{2,k}}{2}\rho^2.
\end{align}
The corresponding ultraviolet initial conditions are
\begin{align}
     U_{0,\Lambda} = \sqrt{\frac{\sigma}{2 \lambda}}, \quad   U_{1,\Lambda} = \sqrt{2 \lambda \sigma}, \quad U_{2,\Lambda} = 2 \lambda, \quad Z_{\Lambda}=1, \quad D_{\Lambda} = D.
\end{align}
We define the running mass in terms of the zero-field two-point
vertex at vanishing frequency and momentum,
$\Delta_k=\Delta_k(\lambda,\sigma)
\equiv\bar{\G}^{(2)}_{21}(P=0)$.
Its infrared limit,
$\Delta\equiv\lim\limits_{k\to0}\Delta_k$,
determines the phase boundary in the $(\lambda,\sigma)$ plane
through the condition $\Delta=0$. Within the present truncation,
$\Delta_k=U_{0,k}U_{1,k}$, and the ultraviolet initial conditions
therefore yield $\Delta_{\Lambda}=\sigma$.

The smallness of the branching rate provides a natural basis
for simplifying the flow equations. Since both $U_{0,\Lambda}$
and $U_{1,\Lambda}$ vanish as $\sqrt{\sigma}$, we retain the
leading non-vanishing contributions in these couplings while
preserving their product in the propagator denominators to
regulate the infrared contributions. The resulting flow equations
take the form

\begin{equation}
\label{eq:flow_low_sigma}
\begin{aligned}
    \partial_s U_{0,k} & = \left(2 U_{1,k} - U_{2,k} U_{0,k}\right)  \mathcal{K}_k, \\
     \partial_s U_{1,k} & =  U_{1,k} U_{2,k} \mathcal{K}_k,\\  
       \partial_s U_{2,k} & = U_{2,k}^2 \mathcal{K}_k, \\
       \partial_s g_k &= \left(-\xi + \eta^{(D)}_k \right)g_k,        
\end{aligned}
\end{equation}
with the anomalous dimensions given by
\begin{align}
     \eta^{(Z)}_k  = 0, \quad
        \eta^{(D)}_k  = \frac{d-1}{2d} (d+\xi)  g_k. 
\end{align}
The loop kernel entering \cref{eq:flow_low_sigma} reads
\begin{align}
    \mathcal{K}_k = \frac{D_k Z_k^{-1} k^{d +2}}{\left(D_k \,k^{2}+U_{0,k} U_{1,k}\right)^{2}}.
\end{align}
Since $\eta^{(Z)}_k=0$ and $Z_{\Lambda}=1$, the field
renormalization factor remains equal to unity throughout the
flow.  To solve the remaining equations analytically,
we make a further approximation. We replace the running mass
in the denominator of the loop kernel by its bare value, $\Delta_{\Lambda}=\sigma$. The kernel then reduces to
\begin{align}
     \mathcal{K}_k = \frac{D_k k^{d +2}}{\left(D_k \,k^{2}+\sigma\right)^{2}}.
\end{align}
Integrating the flow equations for the quartic coupling and
the running mass yields the infrared relation
\begin{align}
\Delta &= \Delta_{\Lambda} + 2 \left( \frac{U_{1,\Lambda}}{U_{2,\Lambda}} \right)^2 ( U_{2,0} - U_{2,\Lambda}),
\end{align}
where the renormalised quartic coupling,
$U_{2,0}=\lim\limits_{k\to0}U_{2,k}$, is given by
\begin{align}
\frac{1}{U_{2,0}} = \frac{1}{U_{2,\Lambda}} + \int\limits_{0}^{\Lambda} \frac{\mathrm{d}k}{k}\mathcal{K}_k.   
\end{align}
Turbulent advection affects the loop kernel through
the running diffusivity. Integrating the flow equation for
the diffusivity gives
\begin{align}
\frac{D_k}{D_{\Lambda}} &= 1 + \frac{g_{\Lambda}(d-1)(d+\xi)}{2\xi d} \left(   \frac{\Lambda^{\xi}}{k^{\xi}} - 1\right).
\end{align}
Introducing the dimensionless quantities
$\tilde{\Delta}=\Delta/(D_{\Lambda}\Lambda^2)$
and $\tilde{U}_{2,0}=U_{2,0}\Lambda^{d-2}/D_{\Lambda}$,
we find that the phase boundary satisfies
\begin{align}
\tilde{\Delta}
&=\tilde{\sigma}
+\frac{\tilde{\sigma}}{\tilde{\lambda}}
\left(\tilde{U}_{2,0}-2\tilde{\lambda}\right) + \mathcal{O}(\tilde{\sigma}^2)=0.
\end{align}
For $\tilde{\sigma}>0$, eliminating the infrared quartic
coupling yields an implicit equation for the critical line
\begin{align}
\label{eq:sl}
\frac{1}{2\tilde{\lambda}}
&= \int\limits_0^1
\frac{h(x)x^{d+1}}{\left[x^2h(x)+\tilde{\sigma}\right]^2}\,\mathrm{d}x,
\qquad
h(x)=1+\frac{g_{\Lambda}(d-1)(d+\xi)}{2\xi d}
\left(x^{-\xi}-1\right).
\end{align}
Here, $x=k/\Lambda$, and $h(x)$ is the running diffusivity
normalized by its ultraviolet value. For fixed $d$, $\xi$, and $g_{\Lambda}$, the right-hand side of
\cref{eq:sl} decreases monotonically with $\tilde{\sigma}$.
Its limit as $\tilde{\sigma}\to0^+$ therefore determines
the minimum annihilation rate $\tilde{\lambda}_{\mathrm{min}}$
above which a positive critical branching rate exists. This threshold is given by
\begin{align}
\label{eq:lambda_min}
\frac{1}{2\tilde{\lambda}_{\mathrm{min}}} = \int\limits_0^1
\frac{x^{d-3}}{h(x)}\,dx.
\end{align}
The infrared convergence of this integral thus determines
whether a finite annihilation threshold exists.
If the integral converges, the critical line terminates at
$(\tilde{\lambda}_{\mathrm{min}},0)$, with
$\tilde{\lambda}_{\mathrm{min}}>0$.
If it diverges, the threshold vanishes, and the critical line
extends to the origin.

\subsection{The case \texorpdfstring{$d=2$}{d = 2}}

We first consider purely diffusive transport, $g_{\Lambda}=0$.
In this case, the integral in \cref{eq:lambda_min} diverges
logarithmically, implying that
$\tilde{\lambda}_{\mathrm{min}}=0$.
For small branching rates, \cref{eq:sl} yields
$1/\tilde{\lambda}=-\ln(\tilde{\sigma})-1
+\mathcal{O}(\tilde{\sigma})$.
The asymptotic behaviour of the critical line is therefore
\begin{align}
\label{eq:cardy}
    \tilde{\sigma}\approx\exp(-1/\tilde{\lambda}-1).
\end{align}
This result reproduces the exponential dependence obtained
by Cardy and T\"auber~\cite{cardy1998field}, up to a
regularisation-dependent prefactor. The critical line thus
approaches the origin exponentially, in agreement with the
numerical results presented in \cref{fig:phase_d2_a}. For $g_{\Lambda}>0$ and $\xi>0$, turbulent advection modifies
the infrared behaviour of the loop kernel, rendering the integral
in \cref{eq:lambda_min} convergent and thereby generating a
finite annihilation threshold. Evaluating the integral explicitly
gives
\begin{align}
    \tilde{\lambda}_{\mathrm{min}}
    = \frac{\xi(\alpha-1)}{2\ln(\alpha)},
    \qquad
    \alpha=\frac{2+\xi}{4\xi}g_{\Lambda}.
\end{align}
For a positive roughness exponent $\xi$, the threshold increases
monotonically with the strength of the turbulent coupling,
in qualitative agreement with \cref{fig:phase_d2_b}.
In the limit $\xi\to0^+$, the threshold vanishes, in agreement
with the behaviour shown in \cref{fig:phase_d2_a}.

\subsection{The case \texorpdfstring{$d=3$}{d=3}}

In three dimensions, the integral in \cref{eq:lambda_min}
converges even in the absence of turbulent advection.
For $g_{\Lambda}=0$, we obtain an annihilation threshold of
$\tilde{\lambda}_{\mathrm{min}}=1/2$, consistent with the
non-perturbative numerical results presented in
\cref{fig:phase_d3_a,fig:phase_d3_b}.  Turbulent advection further increases the threshold,
$\partial\tilde{\lambda}_{\mathrm{min}}/\partial g_{\Lambda}>0$,
in qualitative agreement with the numerical phase diagrams.
In the weak-coupling regime, expanding \cref{eq:lambda_min}
in powers of $g_{\Lambda}$ gives
\begin{equation}
    \tilde{\lambda}_{\mathrm{min}}
    = \frac{1}{2}
    + \frac{3+\xi}{6(1-\xi)}\,g_{\Lambda}
    + \mathcal{O}(g_{\Lambda}^2).
\end{equation}

The analytical results thus reveal a qualitative difference
between the effects of turbulent advection in two and three
dimensions. In $d=2$, advection with $\xi>0$ generates a finite
annihilation threshold, whereas in $d=3$ it raises the threshold
already present in the purely diffusive system. In both dimensions,
advection consequently extends the range of annihilation rates
for which activity persists down to arbitrarily small positive
branching rates.

\section{Conclusions and outlook}
\label{sec:conclusions}

We have investigated the effects of turbulent advection on the absorbing-state phase transition in branching and annihilating random walks with an odd number of offspring. Specifically, we considered the reactions $A\to2 A$ and $2 A \to\emptyset$ in $d=2$ and $d=3$. We modelled the velocity field using the incompressible Kraichnan ensemble with roughness exponent $\xi$ and applied the FRG to the resulting field theory within the LPA$^\prime$ truncation. Within a single theoretical framework, this approach gives access to both the universal infrared properties of the model and the non-universal location of the phase boundary in the space of microscopic reaction rates.

At the universal level, we have identified, in both  $d=2$ and $d=3$, three infrared scaling regimes governed by the DP, combined reaction-advection, and pure-advection fixed points. We have determined their stability domains in the $(d,\xi)$ plane and calculated the associated critical exponents.  In the combined and pure-advection regimes, the dynamic exponent takes the exact value $z=2-\xi$,  a consequence of the non-renormalization of the velocity action. Near the upper critical dimension of DP, $d=4$, our flow equations reproduce the known one-loop fixed-point structure~\cite{AntonovKapustin}.  Since the value $\xi=4/3$, corresponding to the Richardson-Obukhov law, lies within the pure-advection regime in both dimensions, the reaction nonlinearity is asymptotically irrelevant for this choice of velocity statistics. The combined regime, by contrast, requires spatially rougher velocity fields, corresponding to smaller values of $\xi$.

We have found that turbulent advection shifts the phase boundary towards larger values of $\lambda$ in both dimensions. At a given branching rate, a higher annihilation rate is therefore required to reach the absorbing phase. This shift enlarges the active region of the phase diagram. It occurs in the combined reaction-advection regime and persists within the basin of attraction of the DP fixed point, where advection is irrelevant in the infrared.

Our analytical results in the limit of weak branching, $\sigma\to0^+$, support this picture. In the absence of advection, the critical branching rate in $d=2$ vanishes exponentially as the annihilation rate approaches zero, as shown by Cardy and T\"auber~\cite{cardy1996theory,cardy1998field}. In the presence of advection, however, our analysis predicts that in $d=2$ the critical line ends at a finite annihilation threshold for $\xi>0$. In $d=3$, turbulent advection increases the threshold, which is already finite in the purely diffusive model.  In both dimensions, the threshold increases with the turbulent coupling $g_{\Lambda}$, which characterises the amplitude of the velocity fluctuations. The system remains active for any positive branching rate when the annihilation rate lies below this threshold.  These findings suggest that turbulent advection competes with the self-destruction mechanism. By separating particles from their offspring, advection may reduce the probability of their subsequent annihilation. This would explain why a higher annihilation rate (relative to the bare diffusivity $D$) is required to reach the absorbing phase.

The physical limitations of the present model suggest several directions for future research. The prescribed velocity field is Gaussian, incompressible, and delta-correlated in time, and we assume passive advection.  The model therefore neglects non-Gaussian statistics, compressibility, a finite correlation time, and the back-reaction of the particles on the flow. A natural extension of the present analysis would be to incorporate these effects into more realistic
models of turbulent advection, including those based on the stochastic Navier-Stokes equation. The expansion in the branching rate around the pure-annihilation limit~\cite{Wschebor2013} could also be generalised to include advection, which would provide an independent analytical test of the annihilation thresholds predicted here.
Of particular interest is the role of compressibility. Recent simulations of populations subject to an Allee effect have shown that compressible turbulence can reduce the survival (active) region through clustering in convergence zones of the flow~\cite{Bauermann2026}. In our model, incompressible advection enlarges the active region. Whether compressibility can reverse this trend in BARW remains an open question.

Other absorbing-state models previously studied using the FRG, including the pair contact process with diffusion~\cite{Gredat2012PCPD} and the diffusive epidemic process~\cite{Canet2017}, could also be investigated in the presence of advection, a direction that, to our knowledge, remains unexplored within this framework. Particle-based simulations of BARW in synthetic Kraichnan velocity fields or in flows governed by the Navier-Stokes equation could provide independent quantitative tests of the predicted phase boundaries and annihilation thresholds. Such tests could follow the approach previously used to validate FRG phase diagrams~\cite{Canet20041}. Finally, observations of DP criticality in fluid systems~\cite{Sano2016,Lemoult2024} motivate experimental investigations of the interplay between advection and absorbing-state critical behaviour.

\section{Acknowledgements} 

We thank Luk\'{a}\v{s} Mi\v{z}i\v{s}in for valuable discussions
on multiloop renormalization group calculations in BARW models.

\appendix

\section{Fourier conventions, Hessian, and propagators}
\label{app:propagators}

In this appendix, we set out our notation and give explicit expressions for the Hessian of the effective average action, the vertex functions, and the regularised propagator used in the flow equations in the main text. 
The basic building blocks of the flow equations are the functional derivatives of the effective average action $\G_k[\Phi]$ with respect to the collective field $\Phi$. The second functional derivative defines the field-dependent Hessian
\begin{align}
    \G_{ij}^{(2)}(X_1,X_2) = \frac{\delta^2  \G_k[\Phi] }{\delta\Phi_i(X_1) \delta\Phi_j(X_2)}.
\end{align}
To simplify the notation, we suppress the scale index $k$ on
Green functions and vertex functions. We define the Fourier transform
and its inverse by
\begin{align}
    \G_{ij}^{(2)}(X_1,X_2) &= \int_{P_1,P_2}  \G_{ij}^{(2)}(P_1,P_2) \exp(i P_1 X_1 + i P_2 X_2), \quad P_1 X_1 = \p_1 \cdot \x_1 - \omega_1 t_1,\\
     \G_{ij}^{(2)}(P_1,P_2) &= \int_{X_1,X_2}  \G_{ij}^{(2)}(X_1,X_2) \exp(-i P_1 X_1 - i P_2 X_2).
\end{align}

In the truncation defined in \cref{eq:gam_lpa}, the Hessian is block diagonal in field space when the scalar fields are constant in space and time and the velocity vanishes. In position space, it takes the form
\begin{align}
 \G^{(2)}(X_1,X_2)  = \begin{pmatrix}
U_k^{(2,0)}\delta(X_1-X_2) & [-Z_k \partial_{t_1}-D_k\,  \nabla^2_{X_1}+U_k^{(1,1)}]\delta(X_1-X_2) & 0\\ 
[Z_k \partial_{t_1}-D_k \, \nabla^2_{X_1}+U_k^{(1,1)}]\delta(X_1-X_2)  & U_k^{(0,2)}\delta(X_1-X_2) & 0 \\ 
0 & 0 &\mathcal{D}^{-1}(X_1,X_2)
\end{pmatrix},
\end{align}
and its Fourier transform, obtained with the rules above, is
\begin{align}
 \G^{(2)}(P_1,P_2)  = \begin{pmatrix}
U_k^{(2,0)}\delta(P_1+P_2) & [i Z_k \omega_1+D_k  p_1^2+U_k^{(1,1)}]\delta(P_1+P_2) & 0\\ 
[-i Z_k \omega_1+D_k p_1^2+U_k^{(1,1)}]\delta(P_1+P_2) & U_k^{(0,2)}\delta(P_1+P_2) & 0 \\ 
0 & 0 &\mathcal{D}^{-1}(P_1,P_2)
\end{pmatrix}.
\end{align}
Throughout, we denote the derivatives of the effective potential $U_k(\phi_1,\phi_2)$ evaluated at the homogeneous background by
\begin{align}
    U_k^{(n_1,n_2)} = \frac{\partial^{n_1+n_2}}{\partial \phi_1^{n_1} \partial \phi_2^{n_2} } U_k(\phi_1,\phi_2).
\end{align}

Differentiating once more with respect to the fields gives the three-point vertex functions
\begin{align}
\label{eq:g122}
\G_{1 2 2}^{(3)}(X_1,X_2,X_3) = \frac{\delta^3 \G_k[\Phi] }{\delta \phi_1(X_1) \, \delta \phi_2(X_2)\, \delta \phi_2(X_3)} =    \delta(X_1-X_2) \delta(X_1-X_3)  U_k^{(1,2)},
\end{align}
and
\begin{align}
\label{eq:g211}
\G_{2 1 1}^{(3)}(X_1,X_2,X_3) = \frac{\delta^3 \G_k[\Phi] }{\delta \phi_2(X_1) \, \delta \phi_1(X_2)\, \delta \phi_1(X_3)} =    \delta(X_1-X_2) \delta(X_1-X_3)  U_k^{(2,1)},
\end{align}
with the derivatives again taken at the homogeneous background. The advective derivative couples the scalar and velocity sectors and generates a vector-valued mixed vertex. Its component with index $a$ is
\begin{align}
\label{eq:g123}
& \left[\G_{1 2 3}^{(3)}(X_1,X_2,X_3)\right]_a = \frac{\delta^3 \G_k[\Phi] }{\delta \phi_1(X_1) \, \delta \phi_2(X_2)\, \delta v_a(X_3)} =  \delta^{\bot}_{ab}(X_2-X_3) \left[{\nabla_{X_2}}\right]_b \delta(X_2-X_1).
\end{align}
The transverse delta function appearing here reflects the solenoidal character of the velocity field and is given by
\begin{align}
     \delta^{\bot}_{ab}(X) = \int_P \exp(i P X )P_{ab}(\p).
\end{align}
In Fourier space, the mixed vertex takes the form
\begin{align}
& \left[\G_{1 2 3}^{(3)}(P_1,P_2,P_3)\right]_a =  -i Z_k  \left[\p_1\right]_b P_{ba }(\p_3)\delta(P_1+P_2+P_3). 
\end{align}

Finally, the regularized propagator $G^{(2)}$ is the scale-dependent Green function of the theory. We define it as the inverse of the regularised Hessian, so that $(\G^{(2)} +R) \, G^{(2)} = 1 $ in the operator sense. In Fourier space, this relation becomes the convolution identity
 \begin{align}
     \int_Q (\G^{(2)} +R)(P_1,Q)G^{(2)}(-Q,P_2)= \delta(P_1+P_2).
 \end{align}
Owing to the block-diagonal structure, the inversion yields
\begin{align}
\label{eq:propagator_matrix}
 G^{(2)}(P_1,P_2)  = \begin{pmatrix}
-{\displaystyle  \frac{U_k^{(0,2)}}{\e(P_1)}}\delta(P_1+P_2) & {\displaystyle \frac{i Z_k \omega_1+e_k(\p_1)}{\e(P_1)}}\delta(P_1+P_2) & 0\\[15pt] 
{\displaystyle \frac{-i Z_k \omega_1+e_k(\p_1)}{\e(P_1)}}\delta(P_1+P_2) & {\displaystyle -\frac{U_k^{(2,0)}}{\e(P_1)}}\delta(P_1+P_2) & 0 \\ 
0 & 0 &[\mathcal{D}^{-1} + R_k^{v}]^{-1}(P_1,P_2)
\end{pmatrix}.
\end{align}
Here, $e_k(\p) = D_k p^2 +R^{\phi}_k(\p)+ U_k^{(1,1) } $ denotes the frequency-independent part of the off-diagonal scalar entries of the regularised Hessian, and $\e(P) =  \left(Z_k \omega\right)^2 + e_k(\p)^2 - U_k^{(2,0)} U_k^{(0,2)}$ is the common denominator of the scalar block. Together with the vertex functions given above, \cref{eq:propagator_matrix} provides all the ingredients needed to evaluate the right-hand side of the Wetterich equation.

\section{Flow of the effective potential}
\label{app:appflow}

The velocity tadpole is field-independent and therefore does not contribute to the flow of the effective potential. The flow equation is
\begin{align}
   &\partial_s U_k = \int_{P} \frac{e_k(\p) \,  \partial_s R^{\phi}_k(\p)}{\e(P)}  = \frac{Z_k^{-1}}{2} \int_{\p} \frac{e_k(\p) \, \partial_s R^{\phi}_k(\p) }{\sqrt{e_k(\p)^2 - U_k^{(2,0)} U_k^{(0,2)}} }. 
\end{align}
Carrying out momentum integrations using the optimized Litim cutoff, \cref{eq:cutoff}, yields
\begin{align}
\label{eq:uflow_litim}
\partial_s U_k &=  \frac{2 v_d}{d} \, D_k Z_k^{-1} k^{d+2} \left(1 - \frac{\eta^{(D)}_k}{d+2}\right)   \frac{D_k k^2 +U_k^{(1,1)}}{\sqrt{\left(D_k k^2+ U_k^{(1,1)}\right)^2 - U_k^{(2,0)} U_k^{(0,2)}}},
\end{align}
where
\begin{align}
\label{eq:wd}
 v_d = \frac{S_d}{2 (2\pi)^d}, \quad   S_d = \frac{2\pi^{d/2}}{\G(d/2)} .
\end{align}
 Transforming to the dimensionless renormalized variables $\bar{\phi}_{1,2}$ and $u(\bar{\phi}_{1}, \bar{\phi}_{2})$ defined in \cref{eq:renorm_variable} leads directly to the final form of the flow equation, \cref{eq:uflow_res}. For convenience, we additionally apply the rescaling
\begin{align}
\label{eq:rescaling}
\bar{\phi}_{1,2} \to \sqrt{\frac{2 v_d}{d}}\, \bar{\phi}_{1,2}, \quad u _k\to \frac{2 v_d}{d} u_k, \quad g_k \to  \frac{d}{2 v_d} g_k,
\end{align}
which removes the overall prefactor $2 v_d/d$  from \cref{eq:uflow_litim} and from the expressions for $\eta^{(D)}_k$, \cref{eq:etad}, and $\eta^{(Z)}_k$, \cref{eq:etaz}. This rescaling does not affect the critical exponents but merely simplifies the resulting expressions.

\section{Two-point vertex flow and anomalous dimensions}
\label{app:gamma2_flow}

\begin{figure}
    \centering
    \subfigure[]{\includegraphics[width=0.2\textwidth]{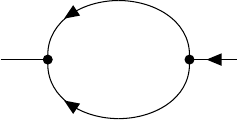}}\hspace{15pt}
    \subfigure[]{\includegraphics[width=0.2\textwidth]{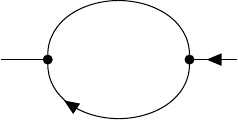}} \hspace{15pt}
    \subfigure[]{\includegraphics[width=0.2\textwidth]{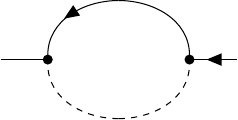}}
    \caption{Diagrams contributing to the flow of the mixed
two-point vertex function, \cref{eq:12flow}.
Solid lines represent the reaction-field propagators and
the dashed line represents the velocity propagator, \cref{eq:propagator_matrix}. Arrows identify
the response-field legs $\phi_2$, and filled circles denote
the three-point vertices, \cref{eq:g122,eq:g211,eq:g123}. Diagrams (a) and (b) show the contributions
from fluctuations of the particle density fields, and diagram (c)
shows the contribution from turbulent advection.}
    \label{fig:two_leg}
\end{figure}

We derive the flow of the mixed two-point vertex by taking
two functional derivatives of the Wetterich equation,
\cref{eq:weq}. The calculation is performed on the
homogeneous and stationary background
$\phi_1=\text{const}$, $\phi_2=0$, and $\vv = 0$. Since the reaction-diffusion part of the microscopic
action vanishes for $\phi_2=0$, this property is
preserved by the RG flow. Consequently,
$U_k(\phi_1,0)=0$ and hence $U_k^{(2,0)}=0$.
Under this condition, the regularised propagator
matrix, \cref{eq:propagator_matrix}, reduces to
\begin{align}
\label{eq:propagator_matrix_bg}
 G^{(2)}(P_1,P_2)  = \begin{pmatrix}
-{\displaystyle  \frac{U_k^{(0,2)}}{(Z_k \omega_1)^2+e_k(\p_1)^2}}\delta(P_1+P_2) & {\displaystyle \frac{1}{-i Z_k \omega_1+e_k(\p_1)}}\delta(P_1+P_2) & 0\\[15pt] 
{\displaystyle \frac{1}{i Z_k \omega_1+e_k(\p_1)}}\delta(P_1+P_2) & 0 & 0 \\ 
0 & 0 &[\mathcal{D}^{-1} + R_k^{v}]^{-1}(P_1,P_2)
\end{pmatrix}.
\end{align}
Substituting the propagator, \cref{eq:propagator_matrix_bg},
into the twice-differentiated Wetterich equation,
we obtain three non-vanishing diagrammatic contributions,
labelled ${\bf (a)}$, ${\bf (b)}$, and ${\bf (c)}$ in \cref{fig:two_leg}. The resulting flow of the mixed two-point vertex reads
\begin{align}
\label{eq:12flow}
\partial_s \bar{\G}_{21}^{(2)}  = - \frac{1}{2}  \hat{\partial}_t \left[  {\bf (a)} + 2 \, {\bf (b)}+ 2 \, {\bf (c)} \right]. 
\end{align}
After evaluating the internal frequency integrals,
we obtain
\begin{align}
\label{eq:g12flow}
\notag 
\partial_s \bar{\G}_{21}^{(2)}(P)  =& \frac{1}{2} Z_k^{-1}U_k^{(1,2)} U_k^{(2,1)} \int_{\q} \frac{2 \partial_s R^{\phi}_k(\q)}{(-i Z_k\omega +e_k(\q)+e_k(\p-\q))^2}  \\ \notag
&-\frac{1}{2}Z_k^{-1} U_k^{(0,2)}\left[U_k^{(2,1)}\right]^2\int_{\q} \partial_s R^{\phi}_k(\q) \bigg{[} \frac{1}{e_k(\q)^2} \frac{1}{-i Z_k\omega+e_k(\q)+e_k(\p-\q)}\\
&+\frac{1}{e_k(\q)e_k(\p-\q)} \frac{e_k(\q)+e_k(\p-\q)}{(-i Z_k\omega+e_k(\q)+e_k(\p-\q))^2}\bigg{]}
-(d-1)\frac{Z_k}{2d} p^2 \int_{\q}\frac{\partial_s R^{v}_k(\q)}{(f(\q)+R^{v}_k(\q))^2 }.
\end{align}
Applying the frequency and momentum projections defined in
\cref{eq:ZD}, together with the definitions of the anomalous
dimensions in \cref{eq:etas}, and introducing the dimensionless
variables of \cref{eq:renorm_variable}, we obtain
 \begin{align}
 \label{eq:eta_general}
    \eta^{(Z)}_k &= \frac{1}{4} u_k^{(1,2)} u_k^{(2,1)} \int_{y} \frac{A(y)}{h(y)^3}-\frac{3}{8} u_k^{(0,2)}\left[u_k^{(2,1)}\right]^2 \int_{y} \frac{A(y)}{h(y)^4},\\[10pt]
    \eta^{(D)}_k &= -u_k^{(1,2)} u_k^{(2,1)} \frac{1}{2 d}\int_{y} y \left[  \frac{A'(y) a'(y)}{h(y)^3}   - \frac{3}{2}  \frac{ A(y) a'(y)^2}{h(y)^4} \right] -\frac{1}{d} u_k^{(0,2)}\left[u_k^{(2,1)}\right]^2 \int_{y} y    \left[ 2\frac{A(y)a'(y)^2}{h(y)^5}  - \frac{A'(y)a'(y)}{h(y)^4}\right]\\ \notag
    &+\frac{d-1}{2d} g_k \int_{y}\frac{A_v(y)}{h_v(y)^2 }. 
\end{align}
Here, $y = q^2/k^2$, and the dimensionless functions are given by 
\begin{equation}
\label{eq:dim_fun}
\begin{aligned}
     A(y) &=\frac{\partial_s R^{\phi}_k(\q)}{D_k k^2} = - y (2 y  r'_{\phi}(y) + \eta^{(D)}_k r_{\phi}(y)),\\
     A_v(y) &= \frac{\partial_s R^{v}_k(\q)}{\gamma^{-1}k^{d+\xi}} = - 2 y^{(d+\xi)/2+1}   r'_v(y),\\
     a(y)&=  \frac{D_k q^2 + R^{\phi}_k(\q)}{D_k k^2}  =  y(1+r_{\phi}(y)),\\
      h(y) &= \frac{e_k(\q)}{D_k k^2} = a(y)+u_k^{(1,1)},\\
     h_v(y) &=\frac{\gamma^{-1} q^{d+\xi} + R^{v}_k(\q)}{\gamma^{-1} k^{d+\xi}}= y^{(d+\xi)/2} (1 + r_v(y)), 
\end{aligned}
\end{equation}
where primes denote differentiation with respect to $y$.
The radial momentum integration measure is
\begin{align}
\int_{y}  &= v_d \int_{0}^{\infty} y^{d/2-1} \mathrm{d}y. 
\end{align}

For the Litim regulators, \cref{eq:cutoff,eq:cutoffv},  \cref{eq:dim_fun} gives $A(y)   = \left(2+\eta^{(D)}_k \,(y -1) \right) \Theta (1-y)$, $A'(y) =\eta^{(D)}_k \, \Theta(1-y)  -2 \delta(1-y)$, $a'(y) = \Theta(y-1)$, and $A_v(y) = (d+\xi) \Theta(1-y)$. Substituting these expressions into \cref{eq:eta_general}
and performing the remaining momentum integrations,
we obtain
\begin{align}
    \eta^{(Z)}_k &= \frac{4 v_d}{d} \left(1 - \frac{\eta^{(D)}_k}{d+2}\right)  \left[ \frac{1}{4} \frac{ u_k^{(1,2)} u_k^{(2,1)}}{(1+u_k^{(1,1)})^3}-\frac{3}{8} \frac{u_k^{(0,2)}\left[u_k^{(2,1)}\right]^2 }{(1+u_k^{(1,1)})^4}\right],\\
    \eta^{(D)}_k &= \frac{2 v_d}{d} \Theta(0) \left[ \frac{1}{2} \frac{ u_k^{(1,2)} u_k^{(2,1)}}{(1+u_k^{(1,1)})^3}-\frac{u_k^{(0,2)}\left[u_k^{(2,1)}\right]^2 }{(1+u_k^{(1,1)})^4}\right]+\frac{d-1}{2d} (d+\xi) \frac{2 v_d}{d}  g_k.
\end{align}
All derivatives of the effective potential are evaluated
at the running stationary background
$\bar{\phi}_1=\bar{\phi}_{1}(k)$, $\bar{\phi}_2=0$. The derivatives of the cutoff functions are understood in the distributional sense, with the convention
$\Theta(0)=1/2$.  Finally, applying the rescaling defined in
\cref{eq:rescaling}, we obtain the expressions
\cref{eq:etad,eq:etaz} used in our calculations.

\section{The stability matrix and critical exponents}
\label{sec:exponents}

\begin{figure}[t!]
\centering
\includegraphics[width=0.5\textwidth]{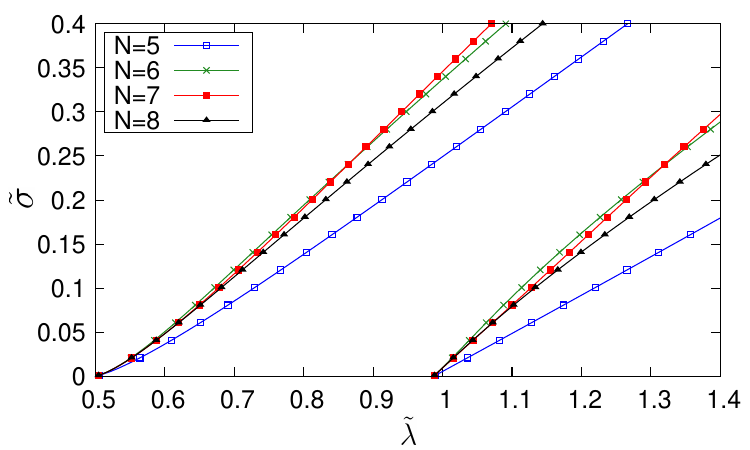}
  \caption{Comparison of phase boundaries at different truncation orders. The curves are shown for $d=3$, $\xi=0.3$, and $g=\{0, 0.8\}$.}
  \label{fig:order_comparison}
\end{figure}

Let $\bar{\tau}_0 = \bar{\tau}_0(s)$ be the running position of the minimum, defined implicitly by the stationarity condition   $\partial_{\bar{\rho}} u_k|_{\bar{\rho}=0, \bar{\tau}=\bar{\tau}_0} = 0$. The Taylor expansion of the potential around this point takes the form \cref{eq:dim_taylor}. Since the expansion point $\bar{\tau}_0(s)$ itself flows with the RG scale, its evolution must be determined consistently. Differentiating the condition $\partial_{\bar{\rho}} u_k|_{\bar{\rho}=0, \bar{\tau}=\bar{\tau}_0} = 0$  with respect to the RG time $s$ yields $  \partial_s \bar{\tau}_0 = \beta_{\tau_0}$, where
\begin{align}
\label{eq:beta0}
    \beta_{\tau_0} = -\frac{c_{0,1} }{u_{1,1}},
\end{align}
and $c_{n,m}\equiv  \left.\left(  \partial^n_{\bar{\tau}} \partial^m_{\bar{\rho}}  \partial_s u_k\right)\right|_{\bar{\rho}=0, \bar{\tau}=\bar{\tau}_0}$. To determine the beta functions for the $u$-couplings, we expand the right-hand side of the RG flow equation, \cref{eq:uflow_res}, around the running minimum $(\bar{\tau}=\bar{\tau}_0, \bar{\rho}=0)$.
This yields a closed set of RG flow equations  for the expansion coefficients $\partial_s  u_{L-2 \ell,\ell+1} =\beta_{L-2 \ell,\ell+1}$, where 
\begin{align}
\label{eq:betas}
\beta_{L-2 \ell,\ell+1} &= c_{L-2 \ell,\ell+1} -c_{0,1} \frac{ u_{L+1-2 \ell,\ell+1}}{u_{1,1}}. 
\end{align} 
The coefficient  $u_{L+1-2 \ell,\ell+1}$  belongs to the $L+1$ sector, and  at $L=N-2$, it is set to zero by the polynomial truncation. At a fixed point, all $\beta$-functions vanish simultaneously, resulting in a nonlinear algebraic system that determines the fixed point $\boldsymbol{u}^*$. Here, $\boldsymbol{u}$ collects all $u$-couplings, including the running minimum $\bar{\tau}_0$ and the turbulent coupling $g_k$. Increasing $N$ improves the approximation \cref{eq:dim_taylor} and the stability of the results provides a convergence check for the truncation scheme (see~\cref{fig:order_comparison}). 

To analyse the linearised RG flow in the vicinity of the fixed point $\boldsymbol{u}^*$, we define
the stability matrix ${\bm\Lambda}$ by
\begin{align}
\label{eq:stab}
    {\bm\Lambda} \equiv  \frac{\partial {\boldsymbol \beta}}{\partial {\boldsymbol u}} + 
    \frac{\partial {\boldsymbol \beta}}{\partial \eta^{(Z)}}  \frac{\partial  \eta^{(Z)}}{\partial {\boldsymbol u}} +  \frac{\partial {\boldsymbol \beta}}{\partial \eta^{(D)}}  \frac{\partial  \eta^{(D)}}{\partial {\boldsymbol u}}.
\end{align}
Here, $\boldsymbol{\beta}$ collects the $\beta$-functions in  \cref{eq:g_flow,eq:beta0,eq:betas}, and all derivatives are evaluated at the fixed point $\boldsymbol{u}^{*}$. The anomalous dimensions $\eta$ enter the flow equations explicitly and depend on the couplings ${\boldsymbol u}$. The first term in ${\bm\Lambda}$ gives the derivative of the flow with respect to ${\boldsymbol u}$ at fixed anomalous dimensions. The second and third terms arise from the chain rule and account for the effect of variations in $\eta$ on the flow.

The eigenvalues of the stability matrix determine how perturbations
around the fixed-point potential scale under the RG flow.  In our
convention, the correlation-length exponent $\nu$ and the leading
correction-to-scaling exponent $\omega$ are given by
\begin{align}
   \nu = - \frac{1}{\operatorname{Re}(\lambda_{\text{rel}})}, \quad \omega = \operatorname{Re}(\lambda_\text{irrel}), 
\end{align}
where $\lambda_{\text{rel}}$ denotes the relevant eigenvalue with the most negative
real part and $\lambda_{\text{irrel}}$ the
leading irrelevant eigenvalue, i.e. the one with the smallest positive real part.

\section{Comparison with the one-loop \texorpdfstring{$\eps$}{epsilon}-expansion}
\label{sec:AK_compare}

The model defined by \cref{eq:action} was studied in $d=4-\eps$ dimensions
within the one-loop $\eps$-expansion in Ref.~\cite{AntonovKapustin}.
Near the upper critical dimension, the quartic vertex is irrelevant
in the infrared and can therefore be neglected. The critical exponents
are expressed as double series in $\eps$ and $\xi$, with the two
expansion parameters treated as quantities of the same order,
i.e. $\eps \sim \xi$. These perturbative results provide a benchmark for the RG flow equations derived in the main text.

To recover these results, we parametrise the scaling potential using
the simplest truncation
$u_k(\bar{\phi}_1,\bar{\phi}_2) = a_k \bar{\phi}_1\bar{\phi}_2+
b_k \bar{\phi}_1\bar{\phi}_2 (\bar{\phi}_1-\bar{\phi}_2) $,
where $a_k$ and $b_k$ are dimensionless real couplings.
Together with the turbulent coupling $g_k$, they determine the truncated
RG flow. Since the perturbative expansion is organised in powers of
$b_k^2$, we introduce the coupling $c_k = b_k^2$. Near the Gaussian fixed point, where $c_k \sim g_k \sim a_k \sim \eps$, the flow equations through second order in $\eps$ are
\begin{equation}
\label{eq:pert_beta}
\begin{aligned}
    \partial_s c_k &= (- \eps  + 3  g_k + 12 c_k) c_k,\\
    \partial_s g_k &= (- \xi  +  c_k + \frac{3}{2} g_k) g_k, \\
    \partial_s a_k &= (-2  + 3 c_k +\frac{3}{2}  g_k) a_k- 2 c_k +\frac{1}{2} c_k g_k - \frac{1}{3} c_k^2.
\end{aligned}
\end{equation}
The $\beta$-functions for $c_k$ and  $g_k$  agree with the one-loop results of Ref.~\cite{AntonovKapustin}
after the conventional rescalings $c_k \to c_k/8$ and $g_k\to g_k/2$.
In Ref.~\cite{AntonovKapustin}, the couplings $ \{u, w, \tau\}$ correspond to $\{c_k, g_k, a_k \}$ in our notation. The last two terms in the third equation can also be neglected because, to first order in $\eps$, they affect neither the location of the fixed point nor the eigenvalues of the stability matrix. We next examine the fixed points of the perturbative RG flow and determine their infrared
stability domains and the associated critical exponents.

\paragraph{Gaussian fixed point} The non-interacting theory corresponds to the trivial fixed point $c^*=g^*=a^*=0$.

\paragraph{DP fixed point} 
In this regime, advection is irrelevant, and the asymptotic
scaling behaviour is governed by the fixed point of the
DP universality class
\begin{align}
c^* = \frac{\eps}{12}, 
\qquad 
g^* = 0, 
\qquad 
a^* = -\frac{\eps}{12}.
\label{eq:FP_DP}
\end{align}
The eigenvalues of the stability matrix $\Lambda$,
defined in \cref{eq:stab}, are
\begin{align}
\lambda_1= -2 + \frac{\eps}{4}, 
\qquad 
\lambda_{2} = \frac{\eps}{12}-\xi,  
\qquad 
\lambda_{3}=\eps.
\label{eq:eigs_DP}
\end{align}
The fixed point is therefore infrared stable for
$\xi < \eps/12$. The corresponding critical exponents are
\begin{align}
\nu = \frac{1}{2}+\frac{\eps}{16}, \quad  \omega = \frac{\eps}{12}-\xi, \quad
\eta^{(D)} = -\frac{\eps}{12}, 
\quad 
\eta^{(Z)} = -\frac{\eps}{6}, 
\quad 
z = 2-\frac{\eps}{12}.
\label{eq:z_DP}
\end{align}
The standard scaling relations give the order-parameter and temporal correlation-length exponents as
\begin{align}
\beta = \frac{d+\eta^{(Z)}}{2}\,\nu = 1-\frac{\eps}{6},
\qquad 
\nu_{\parallel} = z\,\nu = 1+\frac{\eps}{12}.
\label{eq:beta_nupar_DP}
\end{align}

\paragraph{Combined fixed point} In this regime, the interplay between BARW interactions and turbulent fluctuations gives rise to a fully non-trivial fixed point with coordinates
\begin{align}
c^* = \frac{\eps}{10}-\frac{\xi}{5}, \qquad 
g^* = -\frac{\eps}{15}+\frac{4\xi}{5},  \qquad 
a^* = -\frac{\eps}{10}+\frac{\xi}{5}.
\label{eq:FP_mixed}
\end{align}
The corresponding stability matrix has the eigenvalues
\begin{align}
\lambda_1 = -2+\frac{\eps}{5}+\frac{3\xi}{5}, \quad 
\lambda_{\pm} =  \frac{11\eps}{20}-\frac{3\xi}{5}
\pm \frac{\sqrt{161 \eps^{2}-824 \eps \xi +1104 \xi^{2}}}{20},
\label{eq:eigs_mixed}
\end{align}
thus it is stable in the range $ \eps/12 < \xi < \eps/2$. The critical exponents are 
\begin{align}
\nu = \frac{1}{2}+\frac{\eps}{20}+\frac{3\xi}{20}, \quad  \omega = \lambda_{-}, \quad 
\eta^{(D)} = -\frac{\eps}{5}+\frac{7\xi}{5}, 
\quad 
\eta^{(Z)} = -\frac{\eps}{5}+\frac{2\xi}{5}, \quad 
z = 2-\xi.
\label{eq:z_mixed}
\end{align}

\paragraph{Kraichnan fixed point} In this regime, the asymptotic scaling behaviour is governed entirely by turbulent advection, while the BARW interaction is irrelevant. The corresponding fixed point is
\begin{align}
c^* = 0,  \qquad 
g^* = \frac{2 \xi}{3}, 
\qquad 
a^* = 0.
\label{eq:FP_Kraichnan}
\end{align}
The eigenvalues of the stability matrix are
\begin{align}
\lambda_1= -2 + \xi, 
\qquad 
\lambda_{2} = \xi,  
\qquad 
\lambda_{3}=-\eps + 2 \xi.
\label{eq:eigs_Kraichnan}
\end{align}
This fixed point is infrared stable for $ \xi > \eps/2$. 
The corresponding critical exponents are
\begin{align}
\nu = \frac{1}{2-\xi}, \quad  \omega = -\eps + 2 \xi, \quad 
\eta^{(D)} = \xi,
\qquad 
\eta^{(Z)} = 0,
\qquad 
z = 2-\xi.
\label{eq:z_Kraichnan}
\end{align}
The expression for the dynamic critical exponent $z$, \cref{eq:z_mixed,eq:z_Kraichnan}, is exact as a consequence of the non-renormalization of the non-local velocity action.

\bibliographystyle{elsarticle-num}
\bibliography{ref}

\end{document}